\documentclass[aps,prl,reprint,preprintnumbers,superscriptaddress,nofootinbib,floatfix]{revtex4-2}
\usepackage{amsmath,amssymb,bm}
\usepackage{graphicx}
\usepackage{xcolor}
\usepackage[colorlinks=true,linkcolor=blue,citecolor=blue,urlcolor=blue]{hyperref}
\newcommand{\UNISA}{\affiliation{Dipartimento di Fisica ``E.R. Caianiello'', Universit\`a degli Studi di Salerno, Via Giovanni Paolo II, 132, 84084 Fisciano (SA), Italy}}
\newcommand{\INFN}{\affiliation{Istituto Nazionale di Fisica Nucleare, Gruppo Collegato di Salerno, Sezione di Napoli, Via Giovanni Paolo II, 132, 84084 Fisciano (SA), Italy}}

\begin{document}

\title{Dark Radiation from a Dynamical Radial Mode}

\author{Miriam Bulliri}
\email{mbulliri@unisa.it}
\author{Luca Visinelli}
\email{lvisinelli@unisa.it \newline }

\UNISA
\INFN
\date{\today}

\begin{abstract}
In the minimal Higgs portal with one complex scalar singlet, the spontaneous breaking of a global $U(1)$ symmetry produces a massive radial excitation and a Nambu--Goldstone boson, whose populations evolve cosmologically. We solve the coupled Boltzmann equations for the momentum distributions of the Goldstone boson acting as dark radiation (DR) and the radial mode, together with the visible energy density. The competition between radial production, conversion into Goldstones, and late chemical relaxation generates a nonmonotonic dependence of the DR cosmological abundance, parametrized by $\Delta N_{\rm eff}$. Thermal effects near the electroweak (EW) crossover amplify this enhancement, whose parameter range we characterize through two optical depths. Our reference calculation gives $\Delta N_{\rm eff}=0.0804$ for a radial mass $M_K=40\,{\rm GeV}$, a symmetry breaking scale $v_S=10^8\,{\rm GeV}$, and a mixing parameter $\sin\theta=10^{-7}$, compared with $0.027$ for a single thermal Goldstone decoupling above the EW scale. A reduced transport calculation and a matched equilibrium comparison establish the importance of dynamical radial evolution. While the quantitative prediction depends on the parametrization of the plasma absorption, stronger coupling to the visible plasma can suppress DR production from an energetically subdominant mediator produced at early times.
\end{abstract}
\maketitle

\textbf{\textit{Introduction. ---}} Light relics provide a sensitive probe of weakly coupled sectors in the early Universe through their contribution to the effective number of relativistic species, $\Delta N_{\rm eff}$~\cite{Planck:2018vyg, Baumann:2017lmt, AtacamaCosmologyTelescope:2025nti, SimonsObservatory:2025wwn}. A minimal realization arises from the spontaneous breaking of a global $U(1)$ symmetry, with the resulting Nambu--Goldstone boson coupled to the Standard Model (SM) through the Higgs portal~\cite{Weinberg:2013kea, Anchordoqui:2013bfa,Garcia-Cely:2013nin,Cheung:2013oya}. The Goldstone abundance depends on the thermal history of the portal and can differ from estimates based on instantaneous decoupling, owing to quantum statistical effects and continuous production~\cite{Olechowski:2018xxg}. Even a minimal extension of the scalar sector by a single CP-even massive particle can influence the cosmological evolution of Goldstone dark radiation (DR) when thermally accessible.

\begin{figure}[t]
    \centering
    \includegraphics[width=\columnwidth]{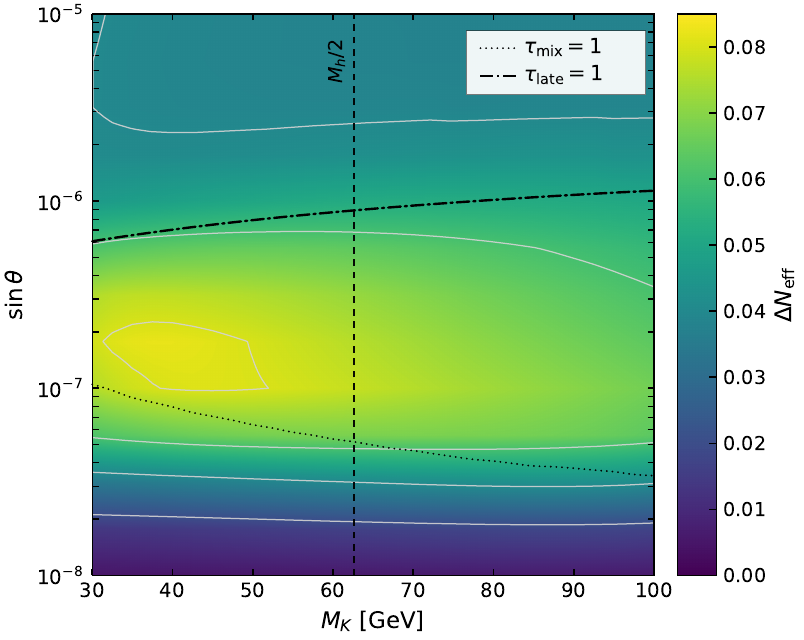}
    \caption{Goldstone dark radiation contribution $\Delta N_{\rm eff}$ in the $(M_K,\sin\theta)$ plane at $v_S=10^8{\rm\,GeV}$, computed with \texttt{DRSCAN}~\cite{visinelli_2026_23295296} using the reference one-loop thermal background and Higgs damping prescription with $c_h=0.05$ and $w(T)$ interpolating over $40$--$80\,{\rm GeV}$. The dotted and dot-dashed contours indicate $\tau_{\rm mix}=1$ and $\tau_{\rm late}=1$, estimating the onset of efficient radial relaxation at curvature crossing and chemical relaxation, respectively. The vertical dashed line marks the $h\to KK$ threshold, $M_K=M_h/2$.}
    \label{fig:parameter_map}
\end{figure}

The cosmological role of radial excitations has been explored in axion models, where thermally produced saxions can decay into relativistic Goldstone bosons~\cite{Graf:2012hb,Bae:2013qr}, while maintaining radial equilibrium during nonrelativistic evolution can suppress this contribution~\cite{Co:2017mop, Berbig:2023uzs}. More generally, massive mediators can depart from equilibrium and modify the DR density of a hidden sector~\cite{Adshead:2022ovo, Myers:2026njv}, while sequential production and momentum dependent transport can influence relic abundances~\cite{Belanger:2020npe, Du:2021jcj,Chatterjee:2026mkh, DEramo:2023nzt, Badziak:2024qjg, Dessert:2025yvk, Barbieri:2026ewj} and their cosmological signatures~\cite{Caloni:2022uya, Impavido:2026baf, Kuss:2026xeq}. Thermal effects across the electroweak (EW) crossover can further enhance radial production through resonant mixing~\cite{Fradette:2018hhl,Bringmann:2021sth}, reshaping the region of enhanced DR. EW-scale radial modes feebly coupled with the SM, while invisible in collider searches can potentially lead to relevant cosmological fingerprints through their decays. To the best of our knowledge, this scenario has not been satisfactorily explored yet.

In this {\it Letter} we show that, in the broken $U(1)$ phase, the competition of radial mode production with its conversion into Goldstones and relaxation with the visible plasma can generate a nonmonotonic DR abundance, parametrized by $\Delta N_{\rm eff}$. The radial excitation $K$ is thermally accessible but not necessarily in equilibrium with the visible plasma. We work in a minimal Higgs portal model augmented by a complex singlet, and we solve the coupled Boltzmann equations for the radial and Goldstone momentum distributions, together with the evolution of the visible energy density. We identify a nonmonotonic dependence of $\Delta N_{\rm eff}$ on the vacuum Higgs--radial mixing angle $\theta$, with a broad enhancement at intermediate mixing. The enhanced region is characterized through two optical depths associated with early radial production and late chemical relaxation. At $M_K=40{\rm\,GeV}$, $v_S=10^8{\rm\,GeV}$, and $\sin\theta=10^{-7}$, the reference calculation gives $\Delta N_{\rm eff}=0.0804$, while the radial energy density remains below one percent of the visible density prior radial population decay. A reduced transport calculation identifies the essential processes and establishes the importance of dynamical radial evolution. We work in units $\hbar=c=1$ and the Planck mass $m_{\rm Pl}=G^{-1/2}$.

\textbf{\textit{Model and thermal relaxation. ---}} We extend the SM by a complex scalar $S$ charged under a global $U(1)$ symmetry,
\begin{align}
    \mathcal L &\supset |D_\mu H|^2+|\partial_\mu S|^2-V(H,S)\,,\\
    V & =-m_H^2H^\dagger H-m_S^2|S|^2+\lambda_H(H^\dagger H)^2\nonumber \\
    & + \lambda_S|S|^4+\kappa|S|^2H^\dagger H\,,
    \label{eq:potential}
\end{align}
where $H$ is the SM Higgs doublet, $D_\mu$ the EW covariant derivative, $m_H^2$ and $m_S^2$ the quadratic mass parameters, $\lambda_H$ and $\lambda_S$ the scalar self-couplings, and $\kappa$ the portal coupling. In the broken vacuum, we parametrize the fields as $H=(0,v+h_0)^T/\sqrt2$ and $S=(v_S+s)e^{ia/v_S}/\sqrt2$, where $h_0$ and $s$ are CP-even quanta in the weak basis and $a$ the massless Goldstone. The vacuum mass eigenstates are $h=c_\theta h_0+s_\theta s$ and $K=c_\theta s-s_\theta h_0$, where $c_\theta=\cos\theta$, $s_\theta=\sin\theta$, and $h$ is the observed Higgs boson~\cite{Robens:2015gla, Robens:2016xkb, Costa:2015llh}. At tree level, fixing $M_h\simeq125\,{\rm GeV}$ and $v\simeq246\,{\rm GeV}$ leaves three independent parameters $(M_K,v_S,\theta)$, which determine the quartic couplings through
\begin{align}
    \lambda_H&=\frac{M_h^2c_\theta^2+M_K^2s_\theta^2}{2v^2},\nonumber\\
    \lambda_S&=\frac{M_h^2s_\theta^2+M_K^2c_\theta^2}{2v_S^2},\qquad \kappa=\frac{(M_h^2-M_K^2)\sin2\theta}{2vv_S}\,.
    \label{eq:physicalmap}
\end{align}
The vacuum reconstruction and stability conditions are detailed in Supplemental Material Sec.~\ref{app:finite_width}.

The Higgs field component of $K$ determines its leading visible interactions, while its derivative coupling to the Goldstones arises from the singlet kinetic term~\cite{Weinberg:2013kea,Anchordoqui:2013bfa,Garcia-Cely:2013nin,Cheung:2013oya}. The vacuum decay widths into Goldstones are
\begin{equation}
    \Gamma(K\to aa)=\frac{c_\theta^2M_K^3}{32\pi v_S^2},\qquad \Gamma(h\to aa)=\frac{s_\theta^2M_h^3}{32\pi v_S^2}\,,
    \label{eq:aawidths}
\end{equation}
while the visible width is approximately $\Gamma(K\to{\rm SM})\simeq s_\theta^2\Gamma_h^{\rm SM}(M_K)$~\cite{Robens:2015gla,Robens:2016xkb}, where $\Gamma_h^{\rm SM}(m)$ is the vacuum decay width into SM particles of a scalar with mass $m$ and SM Higgs couplings~\cite{Djouadi:2005gi}. The channel $h\leftrightarrow KK$, kinematically accessible in vacuum for $M_K<M_h/2$, enters transport through the direct scalar collision approximation described in Supplemental Material Sec.~\ref{app:subhiggs}.

We determine the thermal scalar background by minimizing the effective potential at one loop in Landau gauge, including renormalization group improvement~\cite{Gonderinger:2012rd, Costa:2014qga} and finite counterterms preserving the vacuum tadpoles and CP-even curvature matrix at the reference scale~\cite{Basler:2018cwe, Athron:2024xrh}. The thermal minimum defines the backgrounds $v(T)$ and $v_S(T)$ at visible temperature $T$, while the Hessian at this minimum provides the curvature matrix entering transport. Details of the vacuum loop corrections, thermal functions, and ring resummation are given in Supplemental Material Sec.~\ref{app:thermal}~\cite{Arnold:1992rz, Quiros:1999jp}.

In the EW broken phase, the curvature matrix in the weak basis has diagonal entries $M_{HH}^2(T)$, $M_{SS}^2(T)$, and an off-diagonal entry $M_{HS}^2(T)$. We define the curvature difference $\Delta_{HS}(T)=M_{HH}^2(T)-M_{SS}^2(T)$ and approximate the radial dispersion relation by $E_K(p,T)=\sqrt{p^2+M_K^2(T)}$, with the radial mass $M_K(T)=\sqrt{M_{SS}^2(T)}$, distinct from the vacuum mass eigenvalue $M_K$. Note that $M_K \neq M_K(0)$. The evolution of the Higgs curvature across the EW crossover can induce a thermal curvature crossing at $\Delta_{HS}(T_\star)=0$, enhancing a radial relaxation through mixing~\cite{Fradette:2018hhl}, which is absent in the vacuum approximation. We model the absorptive Higgs damping rate as
\begin{equation}
    \gamma_h(E_K,T)=\frac{M_K(T)}{E_K}\Gamma_h^{\rm SM}\!\left(M_K(T)\right)+c_hT\,w(T)\,,
    \label{eq:Higgsdamping}
\end{equation}
where the first term is the time dilated vacuum width and the second parametrizes additional plasma damping~\cite{Elmfors:1993wj, Biro:1996gf, Eriksson:2024ovi}. We adopt the phenomenological coefficient $c_h=0.05$, with $w(T)$ increasing smoothly from zero below $40\,{\rm GeV}$ to unity above $80\,{\rm GeV}$. The resulting radial relaxation rate is~\cite{Fradette:2018hhl}
\begin{equation}
    \gamma_{\rm mix}(E_K,T)=\frac{|M_{HS}^2(T)|^2\gamma_h(E_K,T)}{\Delta_{HS}^2(T)+[E_K\gamma_h(E_K,T)]^2}\,.
    \label{eq:thermal_relaxation}
\end{equation}
In the vacuum limit, neglecting the absorptive term in the denominator and working at small mixing, Eq.~\eqref{eq:thermal_relaxation} reduces to $\gamma_{\rm mix}\simeq\sin^2\theta\,(M_K/E_K)\Gamma_h^{\rm SM}(M_K)$. The corresponding collision term is $\mathcal C_K^{\rm mix}=\gamma_{\rm mix}(E_K,T)[f_K^{\rm BE}(E_K,T)-f_K(p,t)]$, where $f_K^{\rm BE}$ is the Bose--Einstein (BE) distribution at visible temperature $T$ and zero chemical potential. In the thermal calculation, the absorptive width regulates the enhancement near $T_\star$. Relaxation across the crossing is characterized by the optical depth
\begin{equation}
    \tau_{\rm mix} \equiv \int_{\rm crossing} {\rm d}t\,\gamma_{\rm mix}(E_K,T) \simeq \frac{\pi|M_{HS}^2(T_\star)|^2}{E_\star|\dot\Delta_{HS}(T_\star)|}\,,
    \label{eq:mix_optical_depth}
\end{equation}
assuming a linear crossing, slowly varying mixing and damping parameters, and an integration interval extending beyond the resonant region. We take $E_\star=\sqrt{p_\star^2+M_K^2(T_\star)}$, with representative momentum $p_\star=3T_\star$. The condition $\tau_{\rm mix}\gtrsim1$ estimates efficient radial relaxation across the crossing in the reference thermal prescription.

\textbf{\textit{Cosmological evolution. ---}} We evolve the isotropic phase space distributions of the Goldstone boson and radial mode $f_a(p,t)$ and $f_K(p,t)$, through the coupled Boltzmann equations,
\begin{equation}
    \left(\partial_t - H\,p\,\partial_p\right)f_i(p,t)=\mathcal C_i[f_a,f_K],\qquad i=a,K\,,
    \label{eq:boltzmann}
\end{equation}
together with the visible energy density and the Friedmann equation, adopting the SM equation of state of Ref.~\cite{Saikawa:2018rcs}. Here, $p$ is the physical momentum, $H=\dot b/b$ the Hubble expansion rate, and $b(t)$ the scale factor. We define the effective energy and entropy degrees of freedom through $\rho_{\rm vis}=\pi^2g_*(T)T^4/30$ and $s_{\rm vis}=2\pi^2g_{*s}(T)T^3/45$, respectively. The collision operators include decays and inverse decays of $K\leftrightarrow aa$, production and relaxation of the radial state through interactions with the visible plasma, and $aa\leftrightarrow{\rm SM}$ transfer through mixed scalar propagators. The Goldstone transfer kernel retains the Higgs spectral contribution, while the overlapping radial resonance is subtracted to avoid double counting processes already included through explicit radial production and conversion. The collision operators $\mathcal C_i$ are given in Supplemental Material Sec.~\ref{app:collision_operators}, while the visible bath evolves consistently with total energy conservation. For the relativistic and decoupled Goldstone population, we evaluate
\begin{equation}
    \Delta N_{\rm eff}=\frac{\rho_a(T_f)}{(7/8)(4/11)^{4/3}\rho_\gamma(T_f)},\quad T_f = 10{\rm\,keV}\,,
    \label{eq:neff}
\end{equation}
where $\rho_\gamma(T) = \pi^2T^4/15$ and $\rho_a=(2\pi^2)^{-1}\int_0^\infty{\rm d}p\,p^3f_a$. The evolved distribution determines $\rho_a$ without assuming thermal equilibrium or instantaneous decoupling.

The Goldstone abundance is governed by the net energy transfer into its population. Taking the energy moment of Eq.~\eqref{eq:boltzmann} gives
\begin{equation}
    \frac{{\rm d}}{{\rm d}t}\left(b^4\rho_a\right)=b^4\mathcal Q_a,\qquad \mathcal Q_a\equiv\frac{1}{2\pi^2}\int_0^\infty{\rm d}p\,p^3\mathcal C_a\,,
    \label{eq:energytransfer}
\end{equation}
where $\mathcal Q_a$ contains both forward and inverse reactions. To interpret the coupled evolution, we adopt a Maxwell--Boltzmann (MB) approximation at the visible temperature, with fugacities $z_i\equiv n_i/n_i^{\rm eq}$. The energy transfer through radial conversion is
\begin{equation}
    \mathcal Q_a^{K\leftrightarrow aa}\simeq M_K(T)\Gamma_a(T)n_K^{\rm eq}(z_K-z_a^2)\,,
    \label{eq:net_conversion}
\end{equation}
where $\Gamma_a(T)=M_K^3(T)/[32\pi v_S^2(T)]$. Retaining only mixing induced relaxation and radial conversion, the number moment of Eq.~\eqref{eq:boltzmann} gives
\begin{equation}
    \dot n_K+3Hn_K\simeq -\bar\gamma_{\rm mix}(n_K - n_K^{\rm eq})-\bar\Gamma_a(n_K-z_a^2n_K^{\rm eq})\,,
    \label{eq:radial_number}
\end{equation}
where $\bar\gamma_{\rm mix}$ and $\bar\Gamma_a$ are the corresponding MB thermal averages. Mixing drives $z_K \to 1$, while conversion drives the two populations toward internal chemical equilibrium, $z_K=z_a^2$.

At small mixing, visible interactions cannot efficiently populate an initially underabundant radial state. Since $\bar\gamma_{\rm mix}\propto\sin^2\theta$ at leading order, while $\bar\Gamma_a$ is nearly independent of mixing, increasing the portal coupling enhances radial production. Radial relaxation is further enhanced in the presence of a thermal background. However, during nonrelativistic evolution, the decreasing equilibrium radial abundance and inverse conversion can sustain a radial excess, sourcing the production of Goldstones when $z_K>z_a^2$. In contrast, efficient visible relaxation removes this excess and can induce net Goldstone absorption when $z_K<z_a^2$. The competition between early production and late relaxation, both favored by increasing $\theta$, can generate a nonmonotonic dependence of $\Delta N_{\rm eff}$ on portal mixing, independently of the presence of a thermal curvature crossing.

Assuming visible entropy conservation, and retaining only mixing and conversion, the late dynamics of the Goldstone population can be described by the evolution of the combined yield,
\begin{equation}
    \frac{{\rm d}}{{\rm d}t}(Y_a+2Y_K)\simeq-2\bar\gamma_{\rm mix}(Y_K-Y_K^{\rm eq})\,,
    \label{eq:combined_yield}
\end{equation}
where $Y_i=n_i/s_{\rm vis}$. Radial conversion preserves this combination, while mixing increases or decreases it depending on the sign of the radial departure from equilibrium. When $\bar\gamma_{\rm mix}\ll\bar\Gamma_a$, the relaxation rate of the combined yield near visible equilibrium is $\gamma_{\rm eff}=\bar\gamma_{\rm mix}\,4n_K^{\rm eq}/(n_a^{\rm eq}+4n_K^{\rm eq})$. As derived in Supplemental Material Sec.~\ref{app:integrated_radial}, late chemical relaxation can be described by the optical depth
\begin{equation}
    \tau_{\rm late}\equiv\int_{T\leq M_K/3}{\rm d}t\,\gamma_{\rm eff}(T)\simeq\frac{2.09\,m_{\rm Pl}\Gamma_h^{\rm SM}(M_K)\sin^2\theta}{\sqrt{g_*}M_K^2}\,,
    \label{eq:late_optical_depth}
\end{equation}
where the analytical estimate uses the vacuum masses and rates and neglects variations in $g_*$ and $g_{*s}$. The condition $\tau_{\rm late}\gtrsim1$ indicates efficient damping of chemical departures from equilibrium.

\textbf{\textit{Dark radiation enhancement. ---}} Figure~\ref{fig:parameter_map} shows $\Delta N_{\rm eff}$ in the $(M_K,\sin\theta)$ plane at $v_S=10^8{\rm\,GeV}$, using the reference one loop thermal background. A broad enhancement develops at intermediate mixings, with large $\Delta N_{\rm eff}$ around $M_K\simeq35$--$50\,{\rm GeV}$ and $\sin\theta\sim10^{-7}$. The contours $\tau_{\rm mix}=1$ (dotted) and $\tau_{\rm late}=1$ (dot-dashed) estimate the onset of efficient radial relaxation near the thermal curvature crossing and chemical relaxation during nonrelativistic evolution, respectively. For an initially underabundant radial population, the enhanced region is approximately given by $\tau_{\rm mix}\gtrsim1$ and $\tau_{\rm late}\lesssim1$. At $M_K=40{\rm\,GeV}$, the curvature crossing occurs at $T_\star \simeq 157{\rm\,GeV}$ in the EW broken phase, close to the SM crossover temperature~\cite{DOnofrio:2015gop}. Adopting $g_*\simeq80$ and $\Gamma_h^{\rm SM}(M_K)\simeq1.15\,{\rm MeV}$~\cite{Cheung:2020sbq}, Eq.~\eqref{eq:late_optical_depth} gives $\tau_{\rm late}\simeq2.0\,(\sin\theta/10^{-6})^2$, with $\tau_{\rm late}=1$ at $\sin\theta\simeq7\times10^{-7}$, in agreement with the numerical contour.

Two equilibrium scenarios provide useful benchmarks. A real Goldstone boson decoupling from the SM at $g_{*s}=106.75$ contributes $\Delta N_{\rm eff}\simeq0.027$, while simultaneous relativistic decoupling of both hidden modes at the same epoch, followed by adiabatic entropy transfer in internal equilibrium with vanishing chemical potentials, gives $\Delta N_{\rm eff}^{\rm eq}\simeq0.067$. The abundance obtained from the coupled evolution of both populations can exceed these equilibrium benchmarks. To investigate its origin, we characterize the radial population by $r_K(T)\equiv\rho_K(T)/\rho_{\rm vis}(T)$, where $\rho_K$ and $\rho_{\rm vis}$ are the radial and visible sector energy densities, and define the normalized comoving Goldstone energy
\begin{equation}
    \mathcal D_a(T)\equiv\frac{b^4(T)\rho_a(T)}{b_f^4(7/8)(4/11)^{4/3}\rho_\gamma(T_f)}\,, \label{eq:comoving_DR}
\end{equation}
where $b_f=b(T_f)$. The evolution of $\mathcal D_a$ tracks the accumulated net energy transfer into Goldstones, with $\mathcal D_a(T_f)=\Delta N_{\rm eff}$.

\begin{figure}[t]
    \centering
    \includegraphics[width=\linewidth]{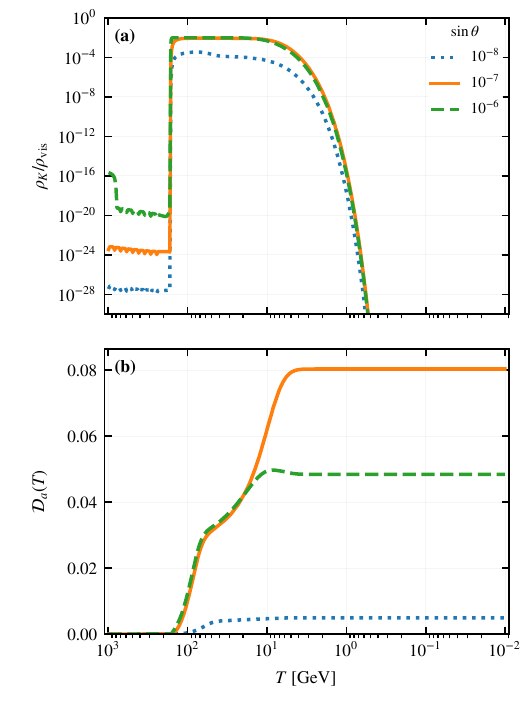}
    \caption{Thermal histories at $M_K=40{\rm\,GeV}$ and $v_S=10^8{\rm\,GeV}$ for $\sin\theta=10^{-8}$ (dotted), $10^{-7}$ (solid), and $10^{-6}$ (dashed), using the reference thermal background and Higgs damping prescription. (a) Radial energy fraction $r_K(T)=\rho_K/\rho_{\rm vis}$. (b) Normalized comoving Goldstone energy $\mathcal D_a(T)$, whose final value is $\Delta N_{\rm eff}$.}
    \label{fig:mechanism}
\end{figure}

Figure~\ref{fig:mechanism} compares the thermal histories at $M_K=40{\rm\,GeV}$ for $\sin\theta=10^{-8}$, $10^{-7}$, and $10^{-6}$, yielding $\Delta N_{\rm eff}=0.00492$, $0.0804$, and $0.0484$, respectively. The distributions are initialized with $f_a=f_K=0$ at $T_{\max}=10^4{\rm\,GeV}$. The small radial population generated through $HH\leftrightarrow KK$ scattering in the EW symmetric phase is followed by a rapid increase near the curvature crossing. Although the two larger mixings yield comparable peak radial energy fractions, $r_K^{\max}\simeq0.009$ and $0.010$, their final DR contributions differ substantially. The comoving Goldstone energy reaches $90\%$ of its final value at $T\simeq7.4{\rm\,GeV}$ for $\sin\theta=10^{-7}$, compared with $17.4{\rm\,GeV}$ for $\sin\theta=10^{-6}$. The prolonged production at intermediate mixing is consistent with incomplete late chemical relaxation.

A calculation that involves a reduced set of collision terms, namely non-resonant mixing and radial conversion, shows that the competition between these two mechanisms is sufficient to generate the nonmonotonic enhancement. A peak value $\Delta N_{\rm eff}\simeq0.059$ is obtained at intermediate values $\theta \sim 10^{-7}$, as detailed in Supplemental Material Sec.~\ref{app:integrated_radial}. The nonmonotonic behavior also persists when the scalar masses and interaction kernels are evaluated using their vacuum expressions. Moreover, the thermal enhancement depends on the phenomenological Higgs damping prescription. At $(M_K,\sin\theta)=(40\,{\rm GeV},10^{-7})$, adopting $c_h=0.02$, $0.05$, and $0.10$ gives $\Delta N_{\rm eff}=0.0729$, $0.0804$, and $0.0832$, respectively. Shifting the interpolation interval of $w(T)$ from $40$--$80\,{\rm GeV}$ to $80$--$170\,{\rm GeV}$ yields $\Delta N_{\rm eff}=0.0577$.

\textbf{\textit{Discussion and conclusions. ---}} The dynamical evolution of a EW-scale massive radial excitation can generate a nonmonotonic dependence of the Goldstone radiation abundance on the radial coupling to the visible plasma. The final Goldstone abundance cannot generally be inferred from a single decoupling temperature, and the evolved momentum distributions differ from a thermal one. For an exactly massless, freely streaming Goldstone, the CMB primarily probes its energy density, coded into $\Delta N_{\rm eff}$, rather than its detailed momentum distribution. In the minimal Higgs portal considered here, the reference thermal calculation yields contributions reaching $\Delta N_{\rm eff}\simeq0.08$, as shown in Fig.~\ref{fig:parameter_map}.

Concerning the impact on cosmological observables, the Simons Observatory (SO) forecasts a goal sensitivity of $\sigma(N_{\rm eff})\simeq0.05$~\cite{SimonsObservatory:2018koc}, while combining SO measurements with large scale polarization measurements from LiteBIRD gives a projected upper limit of $\Delta N_{\rm eff}\simeq0.1$ at $95\%$ confidence in the absence of additional radiation~\cite{Barbieri:2026ewj}. Cosmological observables are independent of collider constraints for the small portal mixings discussed here, as radial production through Higgsstrahlung is suppressed by $\sin^2\theta$~\cite{OPAL:2002ifx,CEPCStudyGroup:2018ghi,FCC:2025lpp,Desai:2026bix}, while both ${\rm BR}(h\to KK)$ and ${\rm BR}(h\to aa)$ are below $10^{-23}$ at our reference point. 

The quantitative predictions depend on the perturbative and gauge dependent thermal potential~\cite{Patel:2011th}, the phenomenological Higgs damping rate, and the approximations in the collision network. The nonmonotonic behavior for $\Delta N_{\rm eff}$ persists even in the vacuum approximation or modifying the phenomenological Higgs damping prescription, showing that the thermal curvature crossing is not essential to the mechanism. More generally, when mediator production and chemical relaxation occur on distinct cosmological timescales, increasing the coupling of an energetically subdominant mediator to the visible plasma can reduce the radiation abundance it produces.

\vspace{0.3cm}
\textit{Code availability.---} The numerical implementation of the radial and Goldstone transport equations is publicly available as \texttt{DRSCAN} on Zenodo~\cite{visinelli_2026_23295296}.

\vspace{0.3cm}
\begin{acknowledgments}
We thank Michael Zantedeschi for constructive discussion. This work is supported by the Istituto Nazionale di Fisica Nucleare (INFN) through the Commissione Scientifica Nazionale 4 (CSN4) Iniziativa Specifica ``Quantum Universe'' (QGSKY), and Commissione Scientifica Nazionale 2 (CSN2) through QUAX, Einstein Telescope and Virgo. LV acknowledges Yi-Fu Cai for the hospitality at the University of Science and Technology of China, where part of this work has been carried out.
\end{acknowledgments}

\bibliographystyle{apsrev4-1}
\bibliography{references}

\clearpage
\onecolumngrid
\begin{center}
\textbf{\large Dark Radiation from a Dynamical Radial Mode}\\[0.08in]
{\it\large Supplemental Material}\\[0.05in]
{Miriam Bulliri, Luca Visinelli}
\end{center}
\setcounter{secnumdepth}{2}
\setcounter{section}{0}
\setcounter{equation}{0}
\setcounter{figure}{0}
\setcounter{table}{0}
\renewcommand{\thesection}{S\arabic{section}}
\renewcommand{\thesubsection}{S\arabic{section}.\arabic{subsection}}
\renewcommand{\theequation}{S\arabic{equation}}
\renewcommand{\thefigure}{S\arabic{figure}}
\renewcommand{\thetable}{S\arabic{table}}
\renewcommand{\theHsection}{supp.\arabic{section}}
\renewcommand{\theHsubsection}{supp.\arabic{section}.\arabic{subsection}}
\renewcommand{\theHequation}{supp.\arabic{equation}}
\renewcommand{\theHfigure}{supp.\arabic{figure}}
\renewcommand{\theHtable}{supp.\arabic{table}}
\makeatletter
\renewcommand{\p@subsection}{}
\makeatother

\section{Vacuum reconstruction and cosmological evolution}

\subsection{Cosmological evolution and radial relaxation}
\label{app:finite_width}

In the mixing convention of the {\it Letter}, $h_0=c_\theta h-s_\theta K$ and $s=s_\theta h+c_\theta K$, giving $M_{HS}^2(0)=\kappa vv_S=(M_h^2-M_K^2)s_\theta c_\theta$ from Eq.~\eqref{eq:physicalmap}. The tree level tadpole conditions are
\begin{equation}
    m_H^2=\lambda_Hv^2+\frac{\kappa}{2}v_S^2,\qquad m_S^2=\lambda_Sv_S^2+\frac{\kappa}{2}v^2\,. \label{eq:supp_tadpoles}
\end{equation}
The reconstruction from physical masses and mixing yields
\begin{equation}
    \lambda_H\lambda_S-\frac{\kappa^2}{4} =\frac{M_h^2M_K^2}{4v^2v_S^2}>0\,. 
    \label{eq:supp_vacuum_determinant}
\end{equation}
For positive vacuum masses, the quartic form in $H^\dagger H-v^2/2$ and $|S|^2-v_S^2/2$ is positive definite. The specified vacuum is a global tree level minimum up to symmetry degeneracies, but not establishing global stability of the loop effective potential. For each point, \texttt{DRSCAN}~\cite{visinelli_2026_23295296} reconstructs the vacuum couplings, thermal background, and collision network.

To solve Eq.~\eqref{eq:boltzmann}, we introduce the logarithmic scale factor and dimensionless comoving momentum
\begin{equation}
    x=\ln\!\left(\frac{b}{b_i}\right),\qquad q=\frac{pb}{T_{\max}b_i}\,, 
    \label{eq:supp_comoving_variables}
\end{equation}
where $b_i$ is the initial scale factor and $T_{\max}$ the initial visible temperature. Since $q$ is conserved under free streaming,
\begin{equation}
    \left.\frac{\partial f_i}{\partial x}\right|_q =\frac{\mathcal C_i[f_a,f_K]}{H},\qquad p=qT_{\max}e^{-x}\,,\quad i=a,K\,.
    \label{eq:supp_boltzmann_q}
\end{equation}
The distributions are evolved on a fixed $q$ grid, with collision terms evaluated at the instantaneous physical momenta and visible bath temperature. The radial distribution is subject to the fast equilibrium projection described in Sec.~\ref{app:validation}. For either species $i=a,K$, the number density, energy density, and pressure are
\begin{equation}
    n_i=\frac{1}{2\pi^2}\int_0^\infty{\rm d}p\,p^2f_i,\qquad \rho_i=\frac{1}{2\pi^2}\int_0^\infty{\rm d}p\,p^2E_if_i,\qquad P_i=\frac{1}{6\pi^2}\int_0^\infty{\rm d}p\,\frac{p^4}{E_i}f_i\,,
    \label{eq:supp_transport_moments}
\end{equation}
where $E_a=p$ and $E_K=\sqrt{p^2+M_K^2(T)}$, with $M_K(T)=\sqrt{M_{SS}^2(T)}$. The expansion rate follows from
\begin{equation}
    H^2=\frac{8\pi G}{3}\left(\rho_{\rm vis}+\rho_a+\rho_K\right)\,.
    \label{eq:supp_friedmann}
\end{equation}
The visible energy density and pressure are supplied by the SM equation of state tables.

The energy moments of the collision operators define
\begin{equation}
    \mathcal Q_i=\frac{1}{2\pi^2}\int_0^\infty{\rm d}p\,p^2E_i\mathcal C_i,\qquad i=a,K\,. \label{eq:supp_energy_sources}
\end{equation}
The Goldstone source agrees with Eq.~\eqref{eq:energytransfer}. The temperature dependent radial mass gives
\begin{equation}
    \dot\rho_K+3H(\rho_K+P_K) =\mathcal Q_K+\frac{{\rm d}M_K^2(T)}{{\rm d}t} \frac{1}{4\pi^2}\int_0^\infty{\rm d}p\,\frac{p^2}{E_K}f_K\,,
    \label{eq:supp_radial_masswork}
\end{equation}
where the last term accounts for the explicit time dependence of the radial dispersion. The visible bath is evolved by imposing total energy conservation within this kinetic description,
\begin{equation}
    \frac{{\rm d}}{{\rm d}t}\left(\rho_{\rm vis}+\rho_a+\rho_K\right) +3H\left(\rho_{\rm vis}+P_{\rm vis}+\rho_a+P_a+\rho_K+P_K\right)=0\,. \label{eq:supp_energy_closure}
\end{equation}
The visible bath compensates both collisional transfer and radial mass variation. This closure conserves energy within the adopted kinetic description rather than providing a complete thermodynamic description of the interacting plasma. Neutrinos and the electromagnetic plasma share a common temperature until the adopted decoupling point, after which the neutrino temperature redshifts independently and the electromagnetic bath undergoes electron--positron entropy redistribution. Precision corrections to neutrino decoupling are neglected. We evolve from $T_{\max}=10^4{\rm\,GeV}$ to $T_f=10{\rm\,keV}$, with $f_a=0$ initially and $f_K=f_K^{\rm BE}$ if the initial visible relaxation criterion is satisfied, or $f_K=0$ otherwise, see Sec.~\ref{app:validation}. Primordial Goldstone populations, coherent radial condensates, topological defects, and production prior to the initial surface are not included. At $T_f$ the Goldstone is relativistic and decoupled, and $\Delta N_{\rm eff}$ is evaluated using Eq.~\eqref{eq:neff}.

While in the EW symmetric phase $M_{HS}^2(T)=0$ and mixing induced relaxation vanishes, in the broken phase the collision operator is
\begin{equation}
    \label{eq:supp_mixcollision}
    \mathcal C_K^{\rm mix}(p,t)= \gamma_{\rm mix}(E_K,T) \left[f_K^{\rm BE}(E_K,T)-f_K(p,t)\right]\,.
\end{equation}
Here $f_K^{\rm BE}(E_K,T)=[\exp(E_K/T)-1]^{-1}$ is the BE distribution at zero chemical potential~\cite{Weldon:1983jn}. At fixed nonzero $\Delta_{HS}$ the rate is nonmonotonic in $\gamma_h$. For $|\Delta_{HS}(T)|\ll E_K\gamma_h(E_K,T)$, Eq.~\eqref{eq:thermal_relaxation} reduces to
\begin{equation}
    \gamma_{\rm mix}(E_K,T)\simeq \frac{|M_{HS}^2(T)|^2}{E_K^2\gamma_h(E_K,T)}\,.
    \label{eq:supp_overdamped_limit}
\end{equation}
Near the crossing, stronger damping suppresses the relaxation rate. This effective kinetic prescription is not a full mixed propagator calculation. The term $c_hT\,w(T)$ enters both the relaxation and spectral kernels, without modifying the real curvature matrix.

\subsection{Goldstone and scalar interactions}
\label{app:subhiggs}

The singlet kinetic term gives the vacuum derivative interactions
\begin{equation}
    |\partial_\mu S|^2\supset \frac{s}{v_S}(\partial_\mu a)(\partial^\mu a) +\frac{s^2}{2v_S^2}(\partial_\mu a)(\partial^\mu a)\,,
    \label{eq:supp_Goldstoneinteraction}
\end{equation}
where the term linear in $s$ gives the decay widths in Eq.~\eqref{eq:aawidths} after rotating to the mass basis. The weak basis portal interactions are
\begin{equation}
    V\supset \frac{\kappa v_S}{2}s h_0^2 +\frac{\kappa v}{2}h_0s^2 +\frac{\kappa}{4}h_0^2s^2\,, 
    \label{eq:supp_weak_vertices}
\end{equation}
in addition to the cubic and quartic interactions from the scalar self-couplings. Defining the direct cubic coupling through $V\supset g_{h_0ss}^{\rm dir}h_0s^2/2$ gives $g_{h_0ss}^{\rm dir}=\kappa v$. The physical coupling, defined through $V\supset g_{hKK}^{\rm phys}hK^2/2$, is obtained by rotating the full cubic scalar potential to the mass basis. Including the doublet, singlet, and mixed cubic interactions gives
\begin{equation}
    g_{hKK}^{\rm phys} =(M_h^2+2M_K^2)s_\theta c_\theta \left(\frac{s_\theta}{v}+\frac{c_\theta}{v_S}\right)\,.
    \label{eq:supp_physical_hKK}
\end{equation}
For $M_K<M_h/2$, the vacuum decay $h\to KK$ is kinematically allowed, with the tree level width
\begin{equation}
    \Gamma_{h\to KK}^{\rm phys}=\frac{|g_{hKK}^{\rm phys}|^2}{32\pi M_h}\left(1-\frac{4M_K^2}{M_h^2}\right)^{1/2}\,.
    \label{eq:supp_hKK_width}
\end{equation}
Using Eq.~\eqref{eq:physicalmap} for $|s_\theta|\ll1$ and $|s_\theta|v_S\ll v$ gives the leading expressions for the direct cubic coupling,
\begin{equation}
    g_{h_0ss}^{\rm dir}\simeq\frac{(M_h^2-M_K^2)s_\theta}{v_S}\,,\qquad
    g_{hKK}^{\rm phys}\simeq\frac{(M_h^2+2M_K^2)s_\theta}{v_S}\,.
\end{equation}
Within this limit, the two couplings agree only for $M_K^2\ll M_h^2$, while at finite $M_K$ their difference is already of leading order in the mixing angle. For $|s_\theta|\ll1$ and $M_h^2s_\theta^2\ll M_K^2$, the reconstructed couplings satisfy
\begin{equation}
    \lambda_S\simeq\frac{M_K^2}{2v_S^2}, \qquad \kappa\simeq \frac{(M_h^2-M_K^2)s_\theta}{vv_S}\,.
    \label{eq:supp_small_mixing}
\end{equation}
The low mass region examined in the {\it Letter} corresponds to small singlet self-interactions and a weak portal coupling.

In the transport calculation, the direct scalar vertices retains the weak basis cubic on the thermal background,
\begin{equation}
    g_{h_0ss}^{\rm dir}(T)=\kappa(T)v(T)\,,
    \label{eq:supp_thermal_hss}
\end{equation}
with the diagonal curvature masses determining the available phase space and the decay and inverse decay included explicitly. For $(M_K,v_S,\sin\theta)=(40{\rm\,GeV},10^8{\rm\,GeV},10^{-7})$, the vacuum couplings are $\lambda_S\simeq8.0\times10^{-14}$ and $\kappa\simeq5.7\times10^{-14}$. The direct scalar vertices are retained in the weak basis, while Higgs--radial mixing is treated through the finite width relaxation kernel of Eq.~\eqref{eq:thermal_relaxation}. 

\subsection{Collision operators in vacuum and in the thermal plasma}
\label{app:collision_operators}

We specify the collision operators entering Eq.~\eqref{eq:boltzmann}, distinguishing the underlying gain minus loss expressions from the approximations adopted in their numerical evaluation. We denote the four momentum by $p_i^\mu=(E_i,\bm p_i)$, its spatial magnitude $p_i=|\bm p_i|$, and the Lorentz invariant phase space measure ${\rm d}\Pi_i={\rm d}^3p_i/[(2\pi)^3 2E_i]$. For $K\leftrightarrow aa$, the radial and Goldstone collision operators contain
\begin{align}
    \mathcal C_K^{aa}(p_K)&=\frac{1}{2E_K}\frac{1}{2!}\int{\rm d}\Pi_1{\rm d}\Pi_2\,(2\pi)^4\delta^{(4)}(p_K^\mu-p_1^\mu-p_2^\mu)|\mathcal M_{Kaa}|^2\mathcal F_{Kaa},
    \label{eq:supp_CK_aa}\\
    \mathcal C_a^{K}(p_1)&=-\frac{1}{2E_1}\int{\rm d}\Pi_K{\rm d}\Pi_2\,(2\pi)^4\delta^{(4)}(p_K^\mu-p_1^\mu-p_2^\mu)|\mathcal M_{Kaa}|^2\mathcal F_{Kaa}\,,
    \label{eq:supp_Ca_K}
\end{align}
where the factor $1/2!$ accounts for the two identical Goldstones in the radial collision operator. No corresponding factor appears in the tagged Goldstone operator, since each radial decay produces two Goldstones. The statistical factor is
\begin{equation}
    \mathcal F_{Kaa}=f_a(p_1)f_a(p_2)[1+f_K(p_K)]-f_K(p_K)[1+f_a(p_1)][1+f_a(p_2)]\,.
    \label{eq:supp_FKaa}
\end{equation}
For BE distributions at common temperature satisfying chemical equilibrium, $\mu_K=2\mu_a$, the statistical factor $\mathcal F_{Kaa}$ vanishes by detailed balance. Inverse decays and Bose enhancement affect the net transfer between the evolving populations.

With vacuum masses and couplings, the squared matrix element for massless Goldstones is $|\mathcal M_{Kaa}^{(0)}|^2=c_\theta^2M_K^4/v_S^2$, reproducing Eq.~\eqref{eq:aawidths}. Using vacuum kinematics $E_K=\sqrt{p_K^2+M_K^2}$ and neglecting inverse processes and stimulated emission in the dilute limit gives
\begin{align}
    \left.\mathcal C_K^{aa}(p_K)\right|_{0,{\rm dilute}}&=-\frac{M_K}{E_K}\Gamma(K\to aa)f_K(p_K),\nonumber\\
    \left.\mathcal C_a^{K}(p_1)\right|_{0,{\rm dilute}}&=\frac{1}{2E_1}\int{\rm d}\Pi_K{\rm d}\Pi_2\,(2\pi)^4\delta^{(4)}(p_K^\mu-p_1^\mu-p_2^\mu)|\mathcal M_{Kaa}^{(0)}|^2f_K(p_K)\,.
    \label{eq:supp_vacuum_C}
\end{align}
The corresponding radial loss into visible states is $-(M_K/E_K)\Gamma(K\to{\rm SM})f_K$, with $\Gamma(K\to{\rm SM})\simeq s_\theta^2\Gamma_h^{\rm SM}(M_K)$ away from scalar thresholds. More generally, in the absence of populated daughter states, the vacuum loss is obtained by summing the open decay widths.

At finite temperature, the reference calculation adopts the diagonal weak basis dispersion relations $E_{h_0}(T) = \sqrt{p^2 + M_{HH}^2(T)}$ and $E_K(T)=\sqrt{p^2 + M_K^2(T)}$, with $M_K^2(T) = M_{SS}^2(T)$. In this prescription, the radial conversion matrix element is $|\mathcal M_{Kaa}|^2=M_K^4(T)/v_S^2(T)$, corresponding to the conversion width $\Gamma_a(T)$ introduced in the {\it Letter}. The weak Higgs quantum $h_0$ has no direct derivative coupling to two Goldstones, while its contribution through mixing is kept in the spectral kernel below. The collision operators in the weak basis prescription are
\begin{align}
    \mathcal C_a&=\mathcal C_a^{K}+\mathcal C_a^{aa\leftrightarrow{\rm SM}}\,,
    \label{eq:supp_Ca_decomp}\\
    \mathcal C_K&=\mathcal C_K^{aa}+\mathcal C_K^{\rm mix}+\mathcal C_K^{\rm scalar}\,.
    \label{eq:supp_CK_decomp}
\end{align}
Mixing induced radial relaxation is described separately by Eq.~\eqref{eq:supp_mixcollision} evaluated at the instantaneous temperature and physical momentum, without additional time dilation or statistical factors. In the EW broken phase, the scalar contribution includes the direct decays and inverse decays $h_0\leftrightarrow KK$ and $K\leftrightarrow h_0h_0$, together with the scattering processes $h_0h_0\leftrightarrow KK$ and $h_0h_0\leftrightarrow h_0K$. In the EW symmetric phase, the mixing relaxation and the Goldstone transfer through mixed propagators vanish, while radial conversion and the scalar processes $K\leftrightarrow HH$ and $HH\leftrightarrow KK$ are included whenever kinematically accessible, accounting for the four real Higgs components. For example, the collision for the direct $h_0\leftrightarrow KK$ channel is
\begin{align}
    \mathcal C_K^{h_0}(p_1)&=\frac{1}{2E_1}\int{\rm d}\Pi_{h_0}{\rm d}\Pi_2\,(2\pi)^4\delta^{(4)}(p_{h_0}^\mu-p_1^\mu-p_2^\mu)|\mathcal M_{h_0KK}^{\rm dir}|^2\mathcal F_{h_0KK}\,,
    \label{eq:supp_CK_h}\\
    \mathcal F_{h_0KK}&=f_{h_0}^{\rm eq}(E_{h_0},T)[1+f_K(p_1)][1+f_K(p_2)]-[1+f_{h_0}^{\rm eq}(E_{h_0},T)]f_K(p_1)f_K(p_2)\,.
    \nonumber
\end{align}
The Higgs occupation is fixed by the visible bath. In the direct vertex approximation, the matrix element is $|\mathcal M_{h_0KK}^{\rm dir}|^2=|g_{h_0ss}^{\rm dir}(T)|^2$, and decay is included when $M_{HH}^2(T)>4M_K^2(T)$.

For comparison with the spectral prescription, consider $a(p_1)a(p_2)\leftrightarrow X(p_3)Y(p_4)$. Its quantum statistical factor is
\begin{equation}
    \mathcal F_{aa;XY}=f_X^{\rm eq}(E_3,T)f_Y^{\rm eq}(E_4,T)[1+f_a(p_1)][1+f_a(p_2)]-f_a(p_1)f_a(p_2)[1+\eta_Xf_X^{\rm eq}(E_3,T)][1+\eta_Yf_Y^{\rm eq}(E_4,T)]\,,
    \label{eq:supp_FaaSM}
\end{equation}
where $f_i^{\rm eq}(E,T)=[e^{E/T}-\eta_i]^{-1}$, with $\eta_i=+1$ for bosons and $-1$ for fermions. The tagged Goldstone $2\leftrightarrow2$ operator has the form
\begin{equation}
    \mathcal C_a^{aa\leftrightarrow XY}(p_1)=\frac{1}{2E_1S_{XY}}\int{\rm d}\Pi_2{\rm d}\Pi_3{\rm d}\Pi_4\,(2\pi)^4\delta^{(4)}(p_1^\mu+p_2^\mu-p_3^\mu-p_4^\mu)|\mathcal M_{aa\to XY}|^2\mathcal F_{aa;XY}\,,    
    \label{eq:supp_Ca_offshell_formal}
\end{equation}
where $S_{XY}=2!$ for identical final particles and $S_{XY}=1$ otherwise. The reference calculation does not evaluate Eq.~\eqref{eq:supp_Ca_offshell_formal} as a complete sum of momentum resolved SM scattering amplitudes, and Goldstone transfer through the Higgs sector is described by a spectral cross section~\cite{Weinberg:2013kea, Olechowski:2018xxg}. Given the Mandelstam invariant $\hat s=(p_1^\mu+p_2^\mu)(p_{1\mu}+p_{2\mu})$, the reference prescription gives
\begin{equation}
    \sigma_{aa\to{\rm SM}}(\hat s,T)=\left|\frac{\hat s}{v_S(T)}\frac{M_{HS}^2(T)}{D_{h_0}(\hat s,T)D_K(\hat s,T)}\right|^2\frac{\gamma_h^{\rm virt}(\sqrt{\hat s},T)}{\sqrt{\hat s}}\,,
    \label{eq:supp_inclusive_spectral_cross_section}
\end{equation}
with inverse propagators
\begin{align}
    D_{h_0}(\hat s,T)&=\hat s-M_{HH}^2(T)+i\sqrt{\hat s}\,\gamma_h^{\rm virt}(\sqrt{\hat s},T),\\
    D_K(\hat s,T)&=\hat s-M_K^2(T)+iM_K(T)\Gamma_K^{\rm tot}(T)\,.
    \label{eq:supp_spectral_propagators}
\end{align}
The virtual Higgs damping rate is
\begin{equation}
    \gamma_h^{\rm virt}(\sqrt{\hat s},T)=\Gamma_h^{\rm SM}(\sqrt{\hat s})+c_hT\,w(T)\,.
    \label{eq:supp_virtual_Higgs_damping}
\end{equation}
The total radial width $\Gamma_K^{\rm tot}(T)$ includes conversion into Goldstones, direct scalar decays, and mixing induced relaxation evaluated at rest. The plasma contribution to the absorptive width is treated as an effective inclusive response rather than a complete set of momentum dependent thermal scattering amplitudes. The spectral prescription retains the leading mixing insertion between the diagonal propagators and does not include the full mixed scalar propagator in the plasma.

To avoid double counting radial production followed by conversion into Goldstones, and the corresponding inverse processes, we adopt a real intermediate state (RIS) subtraction prescription. When both radial conversion and visible relaxation are active, the spectral cross section is set to zero within the interval $|\hat s-M_K^2(T)|<\Delta_{\rm RIS}(T)$, where
\begin{equation}
    \Delta_{\rm RIS}(T) = \min[\max(20M_K(T)\Gamma_K^{\rm tot}(T),10^{-10}M_K^2(T)),0.1M_K^2(T)]\,.
\end{equation}
This finite interval subtraction approximates the removal of the overlapping radial resonance. The Higgs spectral peak is instead retained in the invariant mass integration. No independent Higgs--Goldstone decay operator has zero rate in the weak basis prescription, since the corresponding mixing induced contribution is kept through the spectral kernel in Eq.~\eqref{eq:supp_inclusive_spectral_cross_section}. The spectral cross section enters the MB equilibrium reaction density
\begin{equation}
    \gamma_{aa\leftrightarrow{\rm SM}}^{\rm MB}(T)=\frac{T}{64\pi^4}\int_0^\infty{\rm d}\hat s\,\hat s^{3/2}K_1(\sqrt{\hat s}/T)\,\sigma_{aa\to{\rm SM}}(\hat s,T)\,,
    \label{eq:supp_inclusive_spectral_density}
\end{equation}
where the factor $1/2!$ for identical initial Goldstones is included.

In the numerical implementation, the nonlinear collision terms use equilibrium reaction densities and momentum dependent sources and sinks, with contributions evaluated through the evolving density ratios and statistical factors. Forward and inverse processes use a common equilibrium reaction density, preserving detailed balance at visible equilibrium. In contrast, the mixing operator of Eq.~\eqref{eq:supp_mixcollision} is evaluated directly on the transported radial momentum bins. Independently of the statistical factors, the underlying conversion operators in Eqs.~\eqref{eq:supp_CK_aa} and~\eqref{eq:supp_Ca_K} satisfy the number and energy moment relations
\begin{align}
    \int_0^\infty{\rm d}p\,p^2\mathcal C_a^K&=-2\int_0^\infty{\rm d}p\,p^2\mathcal C_K^{aa}\,,\\
    \int_0^\infty{\rm d}p\,p^3\mathcal C_a^K&=-\int_0^\infty{\rm d}p\,p^2E_K\mathcal C_K^{aa}\,,
\end{align}
which express the conservation of number combination $n_a+2n_K$ and energy in radial conversion, respectively.

\subsection{Integrated Boltzmann equations and radial equilibrium}
\label{app:integrated_radial}

To understand the nonmonotonic dependence of $\Delta N_{\rm eff}$ on the mixing angle $\theta$ shown in Fig.~\ref{fig:parameter_map}, we consider the number and energy moments of the Boltzmann Eq.~\eqref{eq:boltzmann}. We adopt the MB approximation $f_i(p,T)\simeq z_i(T)e^{-E_i/T}$, with fugacities $z_i = n_i / n_i^{\rm eq}(T)$. The equilibrium number densities for the radial and Goldstone modes are
\begin{equation}
    n_K^{\rm eq}(T) = \frac{M_K^2(T)T}{2\pi^2}K_2(x_K),\qquad n_a^{\rm eq}(T)=\frac{T^3}{\pi^2}\,,
\end{equation}
where $x_K\equiv M_K(T)/T$. Taking the number moment of Eq.~\eqref{eq:boltzmann} gives
\begin{equation}
    \dot n_K +3H n_K \simeq \frac{1}{2\pi^2}\int_0^\infty {\rm d} p_K\,p_K^2\,\left[\mathcal C_K^{\rm mix}(p_K) + \mathcal C_K^{aa}(p_K)\right]\,,
\end{equation}
where the collision operators are given in Eqs.~\eqref{eq:supp_mixcollision} and~\eqref{eq:supp_CK_aa}, respectively. In our approximation, the mixing contribution becomes
\begin{equation}
    \frac{1}{2\pi^2}\int_0^\infty{\rm d}p_K\,p_K^2\mathcal C_K^{\rm mix}(p_K)\simeq(n_K^{\rm eq}-n_K)\bar\gamma_{\rm mix}\,,\qquad
    \bar\gamma_{\rm mix}\equiv\frac{1}{2\pi^2n_K^{\rm eq}}\int_0^\infty{\rm d}p_K\,p_K^2e^{-E_K/T}\gamma_{\rm mix}(E_K,T)\,.
    \label{eq:supp_gamma_mix_average}
\end{equation}
Neglecting Bose enhancement in Eq.~\eqref{eq:supp_FKaa} and using energy conservation, $E_K=E_1+E_2$, gives $\mathcal F_{Kaa}\simeq e^{-E_K/T}(z_a^2-z_K)$, so that
\begin{equation}
    \mathcal C_K^{aa}(p_K) \simeq \frac{M_K(T)}{E_K}\,\Gamma_a(T) \,e^{-E_K/T}\,\left(z_a^2-z_K\right)\,,
    \label{eq:supp_CK_aa_MB}
\end{equation}
where $\Gamma_a(T)=M_K^3(T)/[32\pi v_S^2(T)]$ is the radial conversion width evaluated on the thermal background in the weak basis.

Integrating over momentum introduces the thermally averaged conversion rate~\cite{Buchmuller:2004nz}
\begin{equation}
    \bar\Gamma_a(T)\equiv\Gamma_a(T)\frac{K_1(x_K)}{K_2(x_K)}\,.
    \label{eq:supp_Gamma_a_average}
\end{equation}
Since each radial decay produces two Goldstones, the integrated number equations become
\begin{equation}
    \begin{split}
    \dot n_K +3H n_K &= -\bar\gamma_{\rm mix}\,\left(n_K - n_K^{\rm eq}\right) - \bar\Gamma_a\,\left(n_K - z_a^2\,n_K^{\rm eq}\right)\,,\\
    \dot n_a +3H n_a &= 2\bar\Gamma_a\,\left(n_K - z_a^2\,n_K^{\rm eq}\right)\,.
    \end{split}
    \label{eq:supp_reduced_number}
\end{equation}
Relaxation drives the radial abundance toward equilibrium with the visible plasma, $z_K=1$, while conversion drives the radial and Goldstone populations toward chemical equilibrium, $z_K=z_a^2$.

Defining the yields $Y_i\equiv n_i/s_{\rm vis}$ in terms of the visible entropy density $s_{\rm vis}$, and the radial departure from equilibrium $\delta Y_K\equiv Y_K-Y_K^{\rm eq}$, conservation of entropy gives
\begin{equation}
    \begin{split}
    \delta\dot Y_K+\left(\bar\gamma_{\rm mix}+\bar\Gamma_a\right)\delta Y_K &=\left[\gamma_{\rm eq}+\bar\Gamma_a\left(z_a^2-1\right)\right]Y_K^{\rm eq}\,,\\
    \dot Y_a &= 2\bar \Gamma_a\left[\delta Y_K + Y_K^{\rm eq}\left(1 - z_a^2\right)\right]\,,
    \end{split}
    \label{eq:supp_reduced_yields}
\end{equation}
where the depletion rate of the equilibrium radial yield is
\begin{equation}
    \gamma_{\rm eq} \equiv -\frac{{\rm d}\ln Y_K^{\rm eq}}{{\rm d}t} = \dot x_K\frac{K_1(x_K)}{K_2(x_K)}+\frac{{\rm d}\ln g_{*s}}{{\rm d}t} \approx Hx_K K_1(x_K)/K_2(x_K)\,.
    \label{eq:equilibrium_depletion}
\end{equation}
The last approximation neglects variations in the radial mass and entropy degrees of freedom, under which $\gamma_{\rm eq}/\bar\Gamma_a=Hx_K/\Gamma_a$. Equation~\eqref{eq:supp_reduced_yields} identifies two contributions leading to a radial excess, namely the depletion of the equilibrium radial abundance during cosmological cooling and the inverse conversion of an overabundant Goldstone population.

To characterize the net production of Goldstones, we introduce the conversion excess $D_a\equiv Y_K-z_a^2Y_K^{\rm eq}$ and the equilibrium abundance ratio $r\equiv Y_K^{\rm eq}/Y_a^{\rm eq}=x_K^2K_2(x_K)/2$. Equation~\eqref{eq:supp_reduced_yields} gives
\begin{equation}
    \dot D_a=-\bar\gamma_{\rm mix}\delta Y_K-(1+4rz_a)\bar\Gamma_a D_a+z_a^2Y_K^{\rm eq}\left(\gamma_{\rm eq}+2\frac{{\rm d}\ln Y_a^{\rm eq}}{{\rm d}t}\right)\,.
    \label{eq:supp_conversion_excess}
\end{equation}
The first term describes the effect of mixing on the development of the conversion excess, enhancing it when the radial population is underabundant and suppressing it when the radial population exceeds visible equilibrium. The second term drives the system toward internal chemical equilibrium, while the last term accounts for the evolution of the equilibrium abundances. Since $\bar\gamma_{\rm mix}\propto\sin^2\theta$, increasing the mixing allows for a larger radial production at very small $\theta$, but can suppress net Goldstone production and remove the radial excess at larger mixing. Radial overabundance alone does not guarantee net Goldstone production, which requires $z_K>z_a^2$.

The net energy transfer into Goldstones in Eq.~\eqref{eq:net_conversion} is
\begin{equation}
    \mathcal Q_a^{K\leftrightarrow aa}\simeq \frac{M_K(T)}{2}\,\frac{K_2(x_K)}{K_1(x_K)}\,s_{\rm vis}\,\dot Y_a\,.
    \label{eq:supp_energy_yield_relation}
\end{equation}
For negligible initial Goldstone abundance, integration of Eq.~\eqref{eq:energytransfer} yields
\begin{equation}
    \Delta N_{\rm eff}\equiv\frac{8}{7}\left(\frac{11}{4}\right)^{4/3}\frac{\rho_a(t_f)}{\rho_\gamma(t_f)}=\frac{8}{7}\left(\frac{11}{4}\right)^{4/3}\frac{1}{\rho_\gamma(t_f)}\int_{t_i}^{t_f}{\rm d}t\left(\frac{b(t)}{b(t_f)}\right)^4\mathcal Q_a(t)\,,
    \label{eq:supp_integrated_dark_radiation}
\end{equation}
where $t_f$ is chosen after electron--positron annihilation. Assuming conservation of visible entropy, we express the integral in terms of temperature as
\begin{equation}
    \Delta N_{\rm eff} = \frac{120}{7\pi^2}\left(\frac{11}{4}\right)^{4/3}\,\int_{T_f}^{T_{\max}}\frac{{\rm d}T}{T}\,\left(\frac{g_{*s}(T_f)}{g_{*s}(T)}\right)^{4/3}\,\left(1+\frac{1}{3}\frac{{\rm d}\ln g_{*s}}{{\rm d}\ln T}\right)\,\frac{\mathcal Q_a(T)}{H(T)T^4}\,.
    \label{eq:supp_DeltaNeff_temperature}
\end{equation}
The final radiation abundance depends on the integrated competition between radial production, conversion and relaxation, including the redshift and entropy dilution of the energy transferred at different temperatures.

To establish the conditions under which chemical relaxation becomes efficient, we linearize Eq.~\eqref{eq:supp_reduced_yields} around equilibrium with the visible plasma. Defining $\delta Y_a\equiv Y_a-Y_a^{\rm eq}$, the coupled evolution becomes
\begin{equation}
    \frac{{\rm d}}{{\rm d}t}
    \begin{pmatrix}
        \delta Y_K\\
        \delta Y_a
    \end{pmatrix}
    \simeq-
    \begin{pmatrix}
        \bar\gamma_{\rm mix}+\bar\Gamma_a & -2r\bar\Gamma_a\\
        -2\bar\Gamma_a & 4r\bar\Gamma_a
    \end{pmatrix}
    \begin{pmatrix}
        \delta Y_K\\
        \delta Y_a
    \end{pmatrix}
    -
    \begin{pmatrix}
        \dot Y_K^{\rm eq}\\
        \dot Y_a^{\rm eq}
    \end{pmatrix}\,,
    \label{eq:supp_relaxation_matrix}
\end{equation}
The smaller eigenvalue $\lambda$ of the relaxation matrix gives the chemical relaxation mode,
\begin{equation}
    \lambda \simeq
    \begin{cases}
        \displaystyle\bar\gamma_{\rm mix}\frac{4r}{1+4r}\,, & \bar\gamma_{\rm mix}\ll\bar\Gamma_a\,,\\[6pt]
        4r\bar\Gamma_a\,, & \bar\gamma_{\rm mix}\gg(1+4r)\bar\Gamma_a\,.
    \end{cases}
    \label{eq:supp_relaxation_limits}
\end{equation}
Well below the thermal curvature crossing, Eq.~\eqref{eq:thermal_relaxation} in the small mixing regime reduces to $\gamma_{\rm mix}\simeq\sin^2\theta\,(M_K/E_K)\Gamma_h^{\rm SM}(M_K)$, neglecting the absorptive term in the denominator, so that
\begin{equation}
    \frac{\bar\gamma_{\rm mix}}{\bar\Gamma_a}\simeq\frac{32\pi v_S^2\Gamma_h^{\rm SM}(M_K)}{M_K^3}\sin^2\theta\,.
    \label{eq:supp_relaxation_hierarchy}
\end{equation}
For $M_K=40\,{\rm GeV}$ and $v_S=10^8\,{\rm GeV}$, this ratio is approximately $0.018\,(\sin\theta/10^{-6})^2$. The physical origin of this regime can be understood from the combined yield $Y_{\rm tot}\equiv Y_a+2Y_K$, which is conserved by radial conversion alone and satisfies
\begin{equation}
    \dot Y_{\rm tot}=-2\bar\gamma_{\rm mix}\delta Y_K\,.
    \label{eq:supp_hidden_yield_evolution}
\end{equation}
The departure from equilibrium $\delta Y_{\rm tot}\equiv Y_{\rm tot}-Y_{\rm tot}^{\rm eq}$, with $Y_{\rm tot}^{\rm eq}=Y_a^{\rm eq}+2Y_K^{\rm eq}$, then evolves as $\delta\dot Y_{\rm tot}+\gamma_{\rm eff}\delta Y_{\rm tot}\simeq-\dot Y_{\rm tot}^{\rm eq}$, where
\begin{equation}
    \gamma_{\rm eff}(T) \equiv \bar\gamma_{\rm mix}\frac{2x_K^2K_2(x_K)}{1+2x_K^2K_2(x_K)}\,,
    \label{eq:supp_hidden_effective_rate}
\end{equation}
which coincides with the expression for $\lambda$ when $\bar\gamma_{\rm mix} \ll \bar\Gamma_a$. In this regime, mixing depletes the combined yield when the radial population exceeds its equilibrium abundance.
The efficiency of late chemical relaxation during the nonrelativistic evolution of the radial mode is given by the optical depth
\begin{equation}
    \tau_{\rm late} \equiv\int_0^{M_K/3}\frac{{\rm d}T}{T}\left(1+\frac{1}{3}\frac{{\rm d}\ln g_{*s}}{{\rm d}\ln T}\right)\frac{\gamma_{\rm eff}(T)}{H(T)}\,,
    \label{eq:supp_generalized_late_optical_depth}
\end{equation}
where the integration interval selects the nonrelativistic evolution of the radial mode, with negligible contributions at lower temperatures. The condition $\tau_{\rm late}=1$ estimates the onset of efficient damping of chemical departures from equilibrium and defines the corresponding contour in Fig.~\ref{fig:parameter_map}. Together with $\tau_{\rm mix}=1$, it characterizes the region where radial production is efficient but chemical relaxation is incomplete. Neglecting thermal mass corrections and variations in $g_{*s}$, Eq.~\eqref{eq:supp_generalized_late_optical_depth} becomes
\begin{equation}
    \tau_{\rm late}\simeq\frac{m_{\rm Pl}\Gamma_h^{\rm SM}(M_K)\sin^2\theta}{1.66\sqrt{g_*}M_K^2}\int_3^{+\infty}{\rm d}x_K\,\frac{2x_K^3K_1(x_K)}{1+2x_K^2K_2(x_K)} \approx \frac{2.09\,m_{\rm Pl}\Gamma_h^{\rm SM}(M_K)\sin^2\theta}{\sqrt{g_*}M_K^2}\,,
    \label{eq:supp_late_optical_depth_analytic}
\end{equation}
where the dimensionless integral being $\approx 3.467$. Setting $M_K=40\,{\rm GeV}$ with $g_*\simeq80$ and $\Gamma_h^{\rm SM}(M_K)\simeq1.15\,{\rm MeV}$ gives $\tau_{\rm late}\simeq2.0\,(\sin\theta/10^{-6})^2$.x

We solve Eqs.~\eqref{eq:supp_reduced_yields} and~\eqref{eq:supp_DeltaNeff_temperature} with initial conditions $\delta Y_K(t_i)=-Y_K^{\rm eq}(t_i)$ and $Y_a(t_i)=0$ at $T_{\max} = 10^4\,{\rm GeV}$, adopting the same thermal background and mixing kernel as in the momentum dependent calculation and the SM equation of state of Ref.~\cite{Saikawa:2018rcs} and used in \texttt{DRSCAN}. For this, we implement the publicly available code \texttt{DRSCAN-baby}.\footnote{\href{https://github.com/lucavisinelli/DRSCAN-baby.git}{github.com/lucavisinelli/DRSCAN-baby.git}.} In the reduced calculation, we assume visible entropy conservation and neglect the hidden contribution to the expansion rate, $H\simeq H_{\rm vis}$. The radiation abundance is obtained from the integrated energy transfer in Eq.~\eqref{eq:supp_DeltaNeff_temperature}, without imposing the MB equilibrium relation $\rho_a=3Tn_a$ on the resulting energy density.

\begin{figure}[t]
    \centering
    \includegraphics[width=0.7\columnwidth]{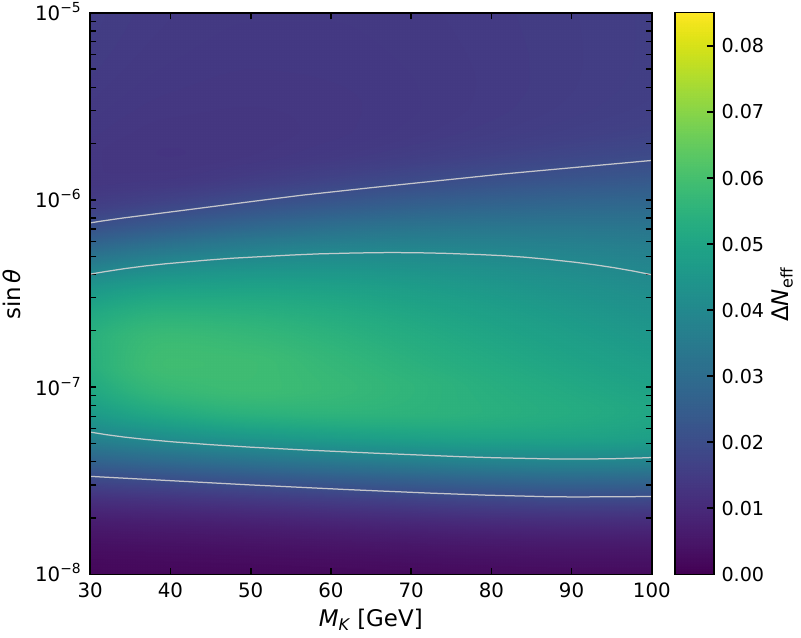}
    \caption{Goldstone dark radiation contribution $\Delta N_{\rm eff}$ in the $(M_K,\sin\theta)$ plane at $v_S=10^8{\rm\,GeV}$, obtained by solving the reduced transport equations in Eq.~\eqref{eq:supp_reduced_yields} and integrating the net energy transfer into Goldstones. We used the reduced code \texttt{DRSCAN-baby}, see text for more information. The calculation retains relaxation induced by mixing and radial conversion in the MB approximation, adopting the same thermal background and Higgs damping prescription as in Fig.~\ref{fig:parameter_map}.}
    \label{fig:reduced_parameter_map}
\end{figure}

The resulting parameter map in Fig.~\ref{fig:reduced_parameter_map} reproduces the enhanced region at intermediate mixing observed in Fig.~\ref{fig:parameter_map}, with a maximum among the sampled points of $\Delta N_{\rm eff}\simeq0.059$ at $M_K=40\,{\rm GeV}$ and $\sin\theta\simeq1.3\times10^{-7}$. At $M_K=40\,{\rm GeV}$, the integrated equations give $\Delta N_{\rm eff}\simeq0.0018$, $0.0574$, and $0.0169$ for $\sin\theta=10^{-8}$, $10^{-7}$, and $10^{-6}$, respectively, compared with $0.0049$, $0.0804$, and $0.0484$ obtained from the momentum dependent calculation. The quantitative differences reflect the limitations of the MB closure, which parametrizes departures from equilibrium through fugacities without resolving the actual momentum distributions, together with the neglect of quantum statistical factors, additional collision processes, and entropy exchange with the visible plasma. Despite these differences, the reduced calculation demonstrates that the competition between relaxation induced by mixing and radial conversion is sufficient to generate the nonmonotonic enhancement.

\section{Thermal effective potential}

\subsection{Field dependent spectrum and vacuum matching}
\label{app:thermal}

We construct the thermal scalar background in the neutral directions $H=(0,\phi)^T/\sqrt{2}$ and $S=\sigma/\sqrt{2}$, with $(\phi,\sigma)=(v,v_S)$ at the reference vacuum. The one-loop effective potential improved by renormalization group (RG), including the resummation of bosonic zero modes, is constructed using standard finite temperature methods~\cite{Coleman:1973jx,Dolan:1973qd,Arnold:1992rz,Quiros:1999jp}, as applied to complex singlet extensions~\cite{Chiang:2017nmu},
\begin{equation}
    V_{\rm eff}(\phi,\sigma;T)=V(\phi,\sigma)+V_{\rm CW}(\phi,\sigma)+V_{\rm CT}(\phi,\sigma)+V_T(\phi,\sigma;T)+V_{\rm ring}(\phi,\sigma;T)\,.
    \label{eq:supp_veff}
\end{equation}
We work in Landau gauge. The potential determines the equilibrium background and real curvature matrix; the absorptive response is specified separately in Sec.~\ref{app:finite_width}.

On the neutral background, Eq.~\eqref{eq:potential} becomes
\begin{equation}
    V(\phi,\sigma)=-\frac{m_H^2}{2}\phi^2-\frac{m_S^2}{2}\sigma^2+\frac{\lambda_H}{4}\phi^4+\frac{\lambda_S}{4}\sigma^4+\frac{\kappa}{4}\phi^2\sigma^2\,.
    \label{eq:supp_tree}
\end{equation}
The field dependent loop masses are calculated using Cartesian fluctuations~\cite{Gonderinger:2012rd, Costa:2014qga, Chiang:2017nmu},
\begin{equation}
    H = \begin{pmatrix}G^+\\
    (\phi+h_0+iG^0)/\sqrt{2}\end{pmatrix},
    \qquad S=\frac{\sigma+s+i\eta}{\sqrt{2}}\,.
    \label{eq:supp_cartesian_fields}
\end{equation}
The Cartesian singlet angular fluctuation $\eta$ agrees with the Goldstone field $a$ to linear order around the broken vacuum transport uses the nonlinear parametrization~\cite{Weinberg:2013kea}. In the $(h_0,s)$ basis, the tree-level CP-even Hessian follows from Eq.~\eqref{eq:supp_tree} and reads~\cite{Gonderinger:2012rd, Chiang:2017nmu}
\begin{equation}
    {\cal M}_{\rm even,tree}^2(\phi,\sigma)=\begin{pmatrix}-m_H^2+3\lambda_H\phi^2+\frac{\kappa}{2}\sigma^2 & \kappa\phi\sigma\\\kappa\phi\sigma & -m_S^2+3\lambda_S\sigma^2+\frac{\kappa}{2}\phi^2\end{pmatrix}\,.
    \label{eq:supp_tree_hessian}
\end{equation}
The three EW Goldstone directions and the singlet angular direction have field dependent curvature masses
\begin{equation}
    m_G^2(\phi,\sigma)=-m_H^2+\lambda_H\phi^2+\frac{\kappa}{2}\sigma^2,\qquad m_\eta^2(\phi,\sigma)=-m_S^2+\lambda_S\sigma^2+\frac{\kappa}{2}\phi^2\,.
    \label{eq:supp_scalar_masses}
\end{equation}
The tadpole conditions in Eq.~\eqref{eq:supp_tadpoles} give $m_G^2(v,v_S)=m_\eta^2(v,v_S)=0$. The  CP-even mass squares $m_1^2(\phi,\sigma)$ and $m_2^2(\phi,\sigma)$ are the eigenvalues of Eq.~\eqref{eq:supp_tree_hessian}. The gauge and top quark masses are $m_W^2=g^2\phi^2/4$, $m_Z^2=(g^2+g'^2)\phi^2/4$, and $m_t^2=y_t^2\phi^2/2$, where $g$ and $g'$ are the EW gauge couplings and $y_t$ is the top Yukawa coupling. These tree-level loop inputs are distinct from the thermal curvature masses.

The Coleman--Weinberg term is evaluated with a regulated real logarithm,
\begin{equation}
    V_{\rm CW}(\phi,\sigma)=\sum_i\frac{d_i m_i^4(\phi,\sigma)}{64\pi^2}\left[\ln\!\left(\frac{\sqrt{m_i^4(\phi,\sigma)+m_{\rm IR}^4}}{Q^2}\right)-c_i\right]\,. \label{eq:supp_cw}
\end{equation}
The signed multiplicities are $(d_1,d_2,d_G,d_\eta,d_W,d_Z,d_t)=(1,1,3,1,6,3,-12)$, where $1,2$ denote the CP-even eigenmodes. In the $\overline{\rm MS}$ scheme, we use $c_i=3/2$ for scalars and the top quark and $c_i=5/6$ for gauge bosons~\cite{Coleman:1973jx,Quiros:1999jp}. The regulator $m_{\rm IR}=1\,{\rm GeV}$ also enters the finite counterterms, rendering the matched Goldstone derivatives finite without fully resumming the Goldstone infrared contributions~\cite{Martin:2014bca}.

To implement vacuum matching for $v_S\gg v$, we introduce the normalized invariant coordinates
\begin{equation}
    X_H = \frac{\phi^2-v^2}{2v},\qquad X_S = \frac{\sigma^2-v_S^2}{2v_S}\,.
    \label{eq:supp_invariant_coordinates}
\end{equation}
These coordinates vanish at the reference vacuum and have unit first derivatives along the corresponding canonically normalized CP-even directions there. We cancel the linear and quadratic Taylor coefficients of the Coleman--Weinberg term $V_{\rm CW}^{(0)}(X_H, X_S)$ at $Q_0=\max(M_h,M_K)$ through
\begin{equation}
    V_{\rm CT}=-A_HX_H - A_SX_S - \frac{1}{2}B_{HH}X_H^2-V_{HS}X_HX_S-\frac{1}{2}V_{SS}X_S^2\,,
    \label{eq:supp_counterterms}
\end{equation}
where $A_I=\left.\partial_{X_I}V_{\rm CW}^{(0)}\right|_0$ and $B_{IJ}=\left.\partial_{X_I}\partial_{X_J}V_{\rm CW}^{(0)}\right|_0$, for $I,J\in\{X_H, X_S\}$. The resulting matching conditions are
\begin{equation}
    \left.\partial_i(V_{\rm CW}+V_{\rm CT})\right|_{v,v_S,Q_0}=0,\qquad \left.\partial_i\partial_j(V_{\rm CW}+V_{\rm CT})\right|_{v,v_S,Q_0}=0,\qquad i,j\in\{\phi,\sigma\}\,.
    \label{eq:supp_matching_conditions}
\end{equation}
The counterterms are fixed at $Q_0$ to preserve the reconstructed zero-temperature tadpoles and CP-even curvature matrix~\cite{Basler:2018cwe, Athron:2024xrh}, without readjustment along the thermal trajectory. These zero-momentum conditions do not fix propagator pole masses or wave function renormalization.

\subsection{RG improvement and thermal resummation}

We evolve the parameters of the potential using the one-loop $\overline{\rm MS}$ RG equations of Refs.~\cite{Gonderinger:2012rd,Costa:2014qga}, retaining only the top Yukawa coupling. We define $\beta_c={\rm d}c/{\rm d}\ln Q$ for each running parameter $c$, while the gauge couplings for $SU(2)_L$, $U(1)_Y$, and $SU(3)_c$ are $g$, $g'$, and $g_s$, respectively. Introducing $A=6y_t^2-\frac{9}{2}g^2-\frac{3}{2}g'^2$, the scalar quartic beta functions are
\begin{align}
    16\pi^2\beta_{\lambda_H}&=24\lambda_H^2+\kappa^2+2A\lambda_H-6y_t^4+\frac{3}{8}\left[2g^4+(g^2+g'^2)^2\right],\\
    16\pi^2\beta_{\lambda_S}&=20\lambda_S^2+2\kappa^2,\\
    16\pi^2\beta_\kappa&=\kappa(4\kappa+12\lambda_H+8\lambda_S+A)\,.
    \label{eq:supp_beta_quartics}
\end{align}
The remaining beta functions are
\begin{align}
    16\pi^2\beta_g&=-\frac{19}{6}g^3,\qquad 16\pi^2\beta_{g'}=\frac{41}{6}g'^3,\qquad 16\pi^2\beta_{g_s}=-7g_s^3,\\
    16\pi^2\beta_{y_t}&=y_t\left(\frac{9}{2}y_t^2-\frac{9}{4}g^2-\frac{17}{12}g'^2-8g_s^2\right),\\
    16\pi^2\beta_{m_H^2}&=(12\lambda_H+A)m_H^2+2\kappa m_S^2,\\
    16\pi^2\beta_{m_S^2}&=8\lambda_Sm_S^2+4\kappa m_H^2\,.
    \label{eq:supp_betas}
\end{align}
In Landau gauge, the Higgs anomalous dimension $16\pi^2\gamma_H=3y_t^2-\frac{9}{4}g^2-\frac{3}{4}g'^2$ determines the running background field through $\phi(Q)=\exp[-\int_{Q_0}^{Q}\gamma_H(\mu)\,{\rm d}\ln\mu]\phi(Q_0)$, while the singlet anomalous dimension vanishes at one loop. The anomalous dimension $\gamma_H$ is distinct from the absorptive response $\gamma_h(E_K,T)$ in the transport kernel. We choose the renormalization scale
\begin{equation}
    Q(T)=\max(Q_0,\xi T),\qquad Q_0=\max(M_h,M_K)\,,
    \label{eq:supp_scale}
\end{equation}
with $\xi=1$ in the reference calculation and $\xi=1/2, 2$ for scale variations. Running is terminated if the conditions $\lambda_H>0$, $\lambda_S>0$, and $\kappa>-2\sqrt{\lambda_H\lambda_S}$ are violated, or if a coupling becomes nonperturbative.

The one-loop thermal contribution is
\begin{equation}
    V_T(\phi,\sigma;T)=\frac{T^4}{2\pi^2}\sum_i d_i J_i\!\left(\frac{m_i^2(\phi,\sigma)}{T^2}\right)\,,
    \label{eq:supp_VT}
\end{equation}
where $m_i^2$ are the undressed tree-level masses and $d_i$ are the signed multiplicities of Eq.~\eqref{eq:supp_cw}. The thermal functions are
\begin{equation}
    J_B(y)=\int_0^\infty{\rm d}u\,u^2\ln\!\left(1-e^{-\sqrt{u^2+y}}\right),\qquad J_F(y)=\int_0^\infty{\rm d}u\,u^2\ln\!\left(1+e^{-\sqrt{u^2+y}}\right)\,. \label{eq:supp_thermal_functions}
\end{equation}
These functions and their first two derivatives are evaluated using a high temperature representation near the origin and a Bessel function expansion at larger positive arguments~\cite{Dolan:1973qd,Quiros:1999jp}. We adopt a real continuation for moderately negative mass squares and reject points with $m_i^2/T^2<-8$.

Bosonic zero modes are resummed with the Arnold--Espinosa ring term~\cite{Arnold:1992rz},
\begin{equation}
    V_{\rm ring}(\phi,\sigma;T)=-\frac{T}{12\pi}\sum_b d_b\left\{\left[\bar m_b^2(\phi,\sigma;T)\right]_+^{3/2}-\left[m_b^2(\phi,\sigma)\right]_+^{3/2}\right\}\,,
    \label{eq:supp_ring}
\end{equation}
where $[x]_+=\max(x,0)$ and $d_b$ counts the scalar and longitudinal gauge zero modes. The scalar thermal mass corrections are~\cite{Chiang:2017nmu}
\begin{equation}
    \Pi_H(T)=T^2\left(\frac{3g^2+g'^2}{16}+\frac{\lambda_H}{2}+\frac{y_t^2}{4}+\frac{\kappa}{12}\right),\qquad \Pi_S(T)=T^2\left(\frac{\lambda_S}{3}+\frac{\kappa}{6}\right)\,. 
    \label{eq:supp_scalar_debye}
\end{equation}
They dress the CP-even scalar block and the angular zero modes. The charged longitudinal gauge mass is $m_{W_L}^2=g^2\phi^2/4+(11/6)g^2T^2$, while the neutral longitudinal masses are obtained by diagonalizing
\begin{equation}
    {\cal M}_{L,0}^2(\phi,T) =
    \begin{pmatrix}
        \frac{1}{4}g^2\phi^2+\frac{11}{6}g^2T^2 & -\frac{1}{4}gg'\phi^2\\-\frac{1}{4}gg'\phi^2 & \frac{1}{4}g'^2\phi^2+\frac{11}{6}g'^2T^2
    \end{pmatrix}\,.
    \label{eq:supp_neutral_debye}
\end{equation}
Equation~\eqref{eq:supp_VT} uses undressed masses to avoid double counting thermal corrections. For comparison, we also consider
\begin{equation}
    V_{T^2}(\phi,\sigma;T)=V(\phi,\sigma)+\frac{1}{2}\Pi_H(T)\phi^2+\frac{1}{2}\Pi_S(T)\sigma^2\,,
    \label{eq:supp_T2potential}
\end{equation}
which omits the Coleman--Weinberg and counterterm contributions, full thermal functions, and ring term.

Minimization in the invariant coordinates of Eq.~\eqref{eq:supp_invariant_coordinates} determines the thermal background $(v(T), v_S(T))$ and the real CP-even curvature matrix
\begin{equation}
    \mathcal H_{ij}(T)=\left.\frac{\partial^2V_{\rm eff}(\phi,\sigma;T)}{\partial\phi_i\partial\phi_j}\right|_{(v(T),v_S(T))},\qquad (\phi_1,\phi_2)=(\phi,\sigma)\,.
    \label{eq:supp_thermal_hessian}
\end{equation}
In the weak CP-even basis, its entries are
\begin{equation}
    M_{HH}^2(T)={\cal H}_{11}(T),\qquad M_{SS}^2(T)={\cal H}_{22}(T),\qquad M_{HS}^2(T)={\cal H}_{12}(T)\,.
    \label{eq:supp_weak_curvatures}
\end{equation}
which enter Eq.~\eqref{eq:thermal_relaxation}. The eigenvalues are curvature mass squares rather than propagator pole masses.

We exclude trajectories restoring the global $U(1)$ symmetry and continue the thermal background with its vacuum asymptote below $T=1\,{\rm MeV}$. The singlet loop contributions use equilibrium thermal statistics, without feedback from the evolving distributions $f_K$ and $f_a$. This approximation and the gauge, scale, and infrared dependence of the effective potential limit the accuracy of the thermal background independently of transport convergence~\cite{Patel:2011th, Athron:2022jyi, Schicho:2022wty}.

\section{Optical depth and spectral diagnostics}
\label{app:diagnostics}

To characterize the enhancement of mixing induced relaxation near the thermal curvature crossing~\cite{Fradette:2018hhl}, we linearize the curvature difference at $\Delta_{HS}(T_\star)=0$ as
\begin{equation}
    \Delta_{HS}(T)\simeq\Delta'_\star(T-T_\star),\qquad \Delta'_\star\equiv\left.\frac{{\rm d}\Delta_{HS}}{{\rm d}T}\right|_{T_\star}\,.
    \label{eq:supp_gap_linear}
\end{equation}
Integrating Eq.~\eqref{eq:thermal_relaxation} along a trajectory of fixed comoving momentum $q$, assuming approximately constant $M_{HS}^2$, $\gamma_h$, $E_K$, and $H$ across the crossing and taking $\dot T\simeq-HT$ (conserved visible entropy and slowly varying $g_{*s}$), gives
\begin{equation}
    \tau_{\rm mix}^{\rm full}(q)\equiv\int_{\rm crossing}{\rm d}t\,\gamma_{\rm mix}(E_K(q,t),T),\qquad \tau_{\rm mix}^{\rm local}(q)\simeq\frac{\pi|M_{HS}^2(T_\star)|^2}{E_\star|\Delta'_\star|H_\star T_\star}\,.
    \label{eq:tau_mix}
\end{equation}
The dotted contour in Fig.~\ref{fig:parameter_map} uses the local estimate at $p_\star=3T_\star$. The absorptive width cancels from the local Lorentzian integral only under these assumptions. The signed transfer through $\gamma_{\rm mix}(f_K^{\rm BE}-f_K)$ also depends on the evolving radial distribution, so changes in $\gamma_h$ can modify the final radiation abundance even when $\tau_{\rm mix}^{\rm local}$ changes little.

For a massless BE distribution with vanishing chemical potential, the number and energy densities are $n_{\rm BE}=\zeta(3)T_a^3/\pi^2$ and $\rho_{\rm BE}=\pi^2T_a^4/30$, where $T_a$ is the reference temperature. The ratio $\rho_{\rm BE}/n_{\rm BE}^{4/3}$ is independent of $T_a$. We define the diagnostic
\begin{equation}
    \mathcal S_a\equiv\frac{\rho_a/n_a^{4/3}}{(\rho/n^{4/3})_{\rm BE}}\simeq\frac{\rho_a/n_a^{4/3}}{5.44935}\,,
    \label{eq:shape}
\end{equation}
where $\mathcal S_a\ne1$ indicates a departure from the BE relation between the number and energy densities. At $v_S=10^8{\rm\,GeV}$ and $\sin\theta=10^{-7}$, we obtain $\mathcal S_a=0.8008$, $0.7692$, and $0.7686$ for $M_K=30$, $40$, and $60{\rm\,GeV}$, respectively. This diagnostic characterizes departures from the thermal reference not captured by $\Delta N_{\rm eff}$ alone, and its convergence should be assessed independently.

\section{Numerical validation}
\label{app:validation}

The parameter survey uses \texttt{DRSCAN} v0.35.5b4~\cite{visinelli_2026_23295296}, with the reference one-loop thermal background and weak basis collision prescription. The production setup (G2) uses $n_T=240$ logarithmic thermal nodes with 96 additional nodes in the EW region, $N_q=480$ comoving momentum nodes on $10^{-5}\leq q\leq100$, a maximum logarithmic scale factor step $\Delta x=0.035$, and an outer correction tolerance $1.25\times10^{-3}$. Evolution extends from $T_{\max}=10^4{\rm\,GeV}$ to $T_f=10{\rm\,keV}$.

To treat rapid radial relaxation, the numerical implementation defines the ratio
\begin{equation}
    \mathcal R_{\rm vis}(T)\equiv\frac{1}{H_{\rm vis}(T)n_K^{\rm eq}(T)}\sum_{j\in{\rm vis}}(\Delta N_{K,j})^2\gamma_j(T)\,,
    \label{eq:supp_Rvis}
\end{equation}
where $H_{\rm vis}(T)=\sqrt{8\pi G\rho_{\rm vis}(T)/3}$, $n_K^{\rm eq}$ is the BE equilibrium radial number density, $\Delta N_{K,j}$ is the change in radial particle number in channel $j$, and $\gamma_j$ is its equilibrium reaction density in the adopted prescription. The mixing contribution uses the BE equilibrium flux. The fast equilibrium projection constrains $f_K$ to equilibrium using entry and exit thresholds $(R_{\rm on},R_{\rm off})=(8100,2430)$ applied to $\mathcal R_{\rm vis}$.

Independent convergence tests use three thermal refinement levels, denoted G1, G2, and P3, with P3 additionally adopting a half spacing shift of the EW grid. Selected P3 trajectories vary the projection thresholds according to
\begin{equation}
    (R_{\rm on},R_{\rm off})\in\{(2700,810),(8100,2430),(24300,7290)\}\,,
    \label{eq:supp_projection_sequence}
\end{equation}
and are compared with unprojected trajectories where available. Independent certification requires agreement of G2 endpoints with the corresponding finest projected and unprojected results within $0.5\%$ for the observables tested. The survey reports G2 endpoints without assuming certification at every point.

Further resolution tests independently increase $N_q$ to 960, reduce $\Delta x$ to $0.0175$ and $0.00875$, increase $n_T$ to 480, and extend the momentum domain to $10^{-6}\leq q\leq200$ with $N_q=960$. At $(M_K,\sin\theta)=(40{\rm\,GeV},10^{-7})$, the thermal refinement and projection comparison agrees in final $\Delta N_{\rm eff}$ within $0.052\%$, while the separate resolution tests yield variations below approximately $0.05\%$ each. The release regression suite comprises 142 passing tests, with 27 reference thermal background and rate arrays agreeing bitwise with the preceding implementation. These tests establish numerical consistency within the adopted physical prescription.

To isolate the effect of radial evolution, we compare trajectories with identical collision inputs and initial distributions ($f_K=f_K^{\rm BE}$ at $T_{\max}$), evolving the radial distribution either dynamically or imposing equilibrium throughout. The reference runs instead use $f_K=0$ at the three benchmark mixing angles. Table~\ref{tab:supp_matchedK} shows that imposing radial equilibrium removes the pronounced maximum among the sampled points, reducing $\Delta N_{\rm eff}$ by approximately $52\%$ at $\sin\theta=10^{-7}$. The dynamical result at this mixing is largely insensitive to the tested initial radial populations, unlike the result at $\sin\theta=10^{-8}$. The maximum reported energy conservation residual is below $1.2\times10^{-7}$, with Friedmann residuals below $7\times10^{-16}$.

\begin{table}[t]
    \centering
    \caption{Goldstone contribution $\Delta N_{\rm eff}$ at $M_K=40{\rm\,GeV}$ and $v_S=10^8{\rm\,GeV}$ for the reference initialization, an initially equilibrated but dynamically evolved radial distribution, and a continuously constrained equilibrium radial distribution. The last two calculations adopt identical initial distributions and collision inputs.}
    \label{tab:supp_matchedK}
    \renewcommand{\arraystretch}{1.15}
    \begin{tabular}{cccc}
        \hline\hline
        $\sin\theta$ & Reference & Dynamical $K$ & Equilibrium $K$ \\
        \hline
        $10^{-8}$ & $0.004922$ & $0.061473$ & $0.039199$ \\
        $10^{-7}$ & $0.080391$ & $0.081602$ & $0.039199$ \\
        $10^{-6}$ & $0.048444$ & $0.048365$ & $0.039198$ \\
        \hline\hline
    \end{tabular}
\end{table}

The changes in $\Delta N_{\rm eff}$ under the tested absorptive Higgs prescriptions exceed the numerical uncertainty. In addition to the variations discussed in the {\it Letter}, changing the interpolation interval of $w(T)$ from $40$--$80{\rm\,GeV}$ to $80$--$170{\rm\,GeV}$ at $(M_K,\sin\theta)=(30{\rm\,GeV},10^{-7})$ reduces $\Delta N_{\rm eff}$ from $0.0752$ to $0.0560$. At the tested low mass benchmark, variations of the thermal background approximation, renormalization scale, and Goldstone infrared prescription separately produce changes below $1\%$. These tests probe specific modeling choices rather than providing a complete theoretical uncertainty estimate.

Figure~\ref{fig:parameter_map} is obtained by triangular interpolation of the G2 production points in $(M_K,\log_{10}\sin\theta)$. Auxiliary edge values stabilize the graphical interpolation but are excluded from the simulated point count and physical extrema. The optical depth contours (Secs.~\ref{app:integrated_radial} and \ref{app:diagnostics}) are diagnostics rather than precise boundaries of the enhanced region.

\end{document}